# Compressive Phase-prior Representation for High-fidelity Diffractive Optical Processing

*Nanxing Chen,[1,2,3,4] Yuxiang Sun,[1,2] Shuo Wang,*[1,2,4] Geyang Qu,[1,2,4] Qingbo Yang,[3] Kairui Cao,*[3] and Jingtian Hu*[1,2,5]*

[1]Ministry of Industry and Information Technology Key Lab of Micro-Nano Optoelectronic Information System, Harbin Institute of Technology (Shenzhen), Shenzhen 518055, Guangdong, P. R. China

[2]Guangdong Provincial Key Laboratory of Semiconductor Optoelectronic Materials and Intelligent Photonic Systems, Harbin Institute of Technology (Shenzhen), Shenzhen 518055, Guangdong, P. R. China

[3]National Key Laboratory of Laser Spatial Information, School of Astronautics, Harbin Institute of Technology, Harbin 150001, Heilongjiang, P. R. China

[4]Photonic Intelligence Ltd., Shenzhen 518055, Guangdong, P. R. China

[5]Key Laboratory of Photonic Technology for Integrated Sensing and Communication, Ministry of Education, Guangdong University of Technology, Guangzhou 510006, China

* hujingtian@hit.edu.cn, cao-kairui@hotmail.com, wangshuo@hit.edu.cn

# Abstract

Diffractive optical networks are emerging as versatile wavefront processing tools with applications including computational imaging and machine vision. However, their design by deep-learning-based optimization suffers from slow convergence as the model grows in size because of the massive design space, leading to compromised performances. This paper reports fast, effective optimization of diffractive processors using highly compressive layer representations developed from physics-guided principles, enabling high-fidelity and parameter-efficient designs. Instead of pixel-wise representations, we significantly reduced the parameter space of optimization by representing the phase-modulation layers with the low-order terms inspired by Zernike polynomials. Compared to conventional diffractive networks, the method realized all-optical sparse-point reconstruction using 99% fewer trainable parameters while retaining more than 70% of the baseline performance. We further demonstrated extraordinary wavefront shaping in design tasks ranging from phase-only holography (SSIM up to 0.81) and structured-light generation (modal purity of up to 99.8%). Experiments further validated the machine-learning and wavefront-shaping abilities of the diffractive chip designed by the compressive approach. Overall, our physically-guided training approach provided a fast, effective design technique of optical processors for versatile wavefront control.

# 1. Introduction

The ability to manipulate the optical wavefront[1-13] is critical to diverse futuristic technologies including multidimensional computational imaging[14], three-dimensional holography[15-30], and fast optical communication[31]. Flat photonic devices such as diffractive optical elements[32-36] and metasurfaces[37-49] empower versatile wavefront shaping at subwavelength scale within compact device footprints. Emerging multi-layer architectures[50-57] (e.g. diffractive optical networks) further enable intelligent visual information processing with additional design degrees of freedoms distributed over the 3D space. In such systems, the fidelity and throughput of the wavefront processing are limited by the scale of the optical neural networks, which determines their performances in complex tasks. However, the optimization of these multi-layered processors is typically performed based on a deep-learning-training process that slows down quickly as the physical model grows in size[12,58,59]. One major reason is that the diffractive/metasurface layers are represented in a pixel-by-pixel manner, thereby forming a gigantic high-dimensional design space that precludes fast convergence[1-13,60]. This approach lacks guidance by physical constraints and may introduce random high-spatial-frequency features[61] that compromise the performance of these free-space devices after training.

Physically consistent regularizations of the phase-modulation profiles provide a natural route to reduce this search burden[62,63]. Among these methods, low-order phase functions potentially offer interpretable optical transformations that form the basis for the design of diffractive/metasurface layers[64-66]. For example, linear phase terms control the transverse wavevectors that define beam steering, whereas quadratic and cross-quadratic terms describe focusing, defocusing and astigmatic modulation[67-69]. Accordingly, polynomials and modal bases, including Zernike polynomials, have been widely used for wavefront aberration correction and beam shaping in adaptive optics, pupil engineering, and lens modelling[66,70-73]. In general, these functions can capture the smooth, long-range envelop of wavefront structures using concise representations with significantly fewer design parameters[65,66,70]. However, diffractive processors also have localized, high-frequency features[2,5] that cannot be represented by low-order terms of these polynomials but are critical for high-fidelity wavefront manipulation and computing[63,67-69]. Strategies that capture both coarse and fine features of the free-space processors within a small parameter space are still needed to realize fast optimization while maintaining performance.

Here we show a compressive phase-prior representation (CPR) that promotes accelerated training of diffractive neural networks via physics-informed parameter-efficient representations of the model. Inspired by low-order Zernike phase components, CPR constructed a spatially varying phase prior from a small number of trainable low-resolution coefficient matrices and fixed coordinate fields and then fused it with a full-resolution residual phase. In sparse-point reconstruction tasks involving handwritten digits and fashion items, CPR-based diffractive networks achieved the same performance as the baseline model using ~70% fewer training epochs. We further demonstrated the realization of a diffractive processor with ~70% of the baseline performance while using 1% of the trainable optical neurons, which reduced the design space by 2 orders of magnitude. In holographic display and multifocal wavefront generation, CPR-based diffractive networks achieved structural similarity index measure values of up to 0.99. In structured-light generation, our design approach achieved a modal purity of up to 99.8%, effectively reducing modal crosstalk introduced by random phase noise. These results established CPR as a general initialization strategy for diffractive networks towards efficient training and programmable wavefront processing at scale.

# 2. Results

## 2.1 Diffractive networks by compressive phase-prior representations

The core of the CPR framework was to replace the previous pixel-by-pixel representation of diffractive layers with a set of physically structured phase priors, $\phi_{\ell,\mathrm{CPR}}(x, y)$ ,while retaining the pixel-level phase distribution as a residual term for fine control over the wavefront. For the $l^{th}$ diffractive layer, we first defined normalized coordinate fields $x$ and $y$ ($x$-$y$ is real-space in-plane coordinates) over the modulation aperture and constructed a set of 6 Zernike-inspired low-order phase bases, including 1, $x$, $y$, $x^2$, $xy$, and $y^2$. The structured physical phase profiles were then written as,

$$\phi_{\ell,\mathrm{CPR}}(x, y) = \sum_{m=1}^{6} c_{\ell,m}(x, y) B_m(x, y) \tag{1}$$

where $B_m(x, y)$ denoted the $m^{th}$ low-order phase basis, and $c_{\ell,m}(x, y)$ was the corresponding spatially varying coefficient matrix. These coefficients were trainable optical neurons defined on a low-resolution grid and initialized randomly and were bilinearly upsampled to the full modulation resolution of the diffractive layers when used in the forward model. The phase of the $l^{th}$ diffractive layer was obtained by combining this low-order physical phase with a full-resolution residual phase,

$$\phi_{\ell,\mathrm{CPR}}(x, y) = \mathrm{wrap}\left[\phi_{\ell,\mathrm{CPR}}(x, y) + \epsilon_{\ell}(x, y)\right] \tag{2}$$

where $\epsilon_{\ell}(x, y)$ denoted the residual phase-modulation profile which was initialized pixel-wise to introduce high-spatial-frequency freedom and stochastic diversity, whereas the CPR terms defined the overall envelope for design. After initialization, the phase variables were optimized through the same differentiable wave-propagation model as the baseline diffractive networks. Thus, CPR did not constrain the final solution to a low-order subspace, but instead guided the optimization toward a physically meaningful region of the high-dimensional phase space.

**Figure 1a** schematically shows the construction of a typical CPR-based diffractive layer from a series of low-order phase priors and a residual phase profile. The compressed physical representation of phase profile was formed by combining six low-order Zernike terms modified by their corresponding trainable low-resolution coefficients (each with $16 \times 16$ parameters). Importantly, this representation contained only approximately 1% of the trainable optical parameters used in the baseline diffractive network with $350 \times 350$ trainable parameters/units in each layer. **Figure 1b** illustrates the core advantages of CPR-based diffraction networks, which separates coarse wavefront modulation from high-frequency features, thereby guiding the optimization process toward a more physically meaningful region of the solution space, obtaining a better solution with fewer optimization steps with higher performance. **Figure 1c** shows the applications enhanced by CPR-accelerated training of diffractive processors including a photonic computing task of sparse-point reconstruction and wavefront manipulation tasks ranging from holographic display to multipoint beam focusing and structured-light generation. For all diffractive devices in this study, we adopted a reflection-mode configuration with 3 layers (see **Methods** section for details). Each layer contained $350 \times 350$ trainable diffractive neurons, which were upsampled to $700 \times 700$ modulation pixels by nearest-neighbor interpolation for optical implementation. The modulation pixel size was $3.6 \times 3.6$ $\mu m^2$ corresponding to an effective trainable-neuron size of $7.2 \times 7.2$ $\mu m^2$ after $2 \times 2$ pixel sharing. Each trainable neuron carried a transmissive phase coefficient ranging from 0 to $2\pi$. The input beam or image to the diffractive processor was generated using a 635 nm laser, with a physical aperture of approximately 2.52 × 2.52 mm and a sampling resolution of $700 \times 700$ (see **Methods** section). Sparse-point reconstruction highlights the ability of diffractive networks to recover dense optical information from severely undersampled inputs, with potential applications in light detection and ranging (LiDAR), low-light imaging and high-speed machine vision. Wavefront-manipulation tasks further demonstrate the substantial potential of diffractive networks for compact displays, parallel optical addressing and optical communications**.** These demonstrations indicated that CPR could capture the regularity of optical transformations before training, enabling an efficient and physically guided parameter search in high-dimensional optimization process.

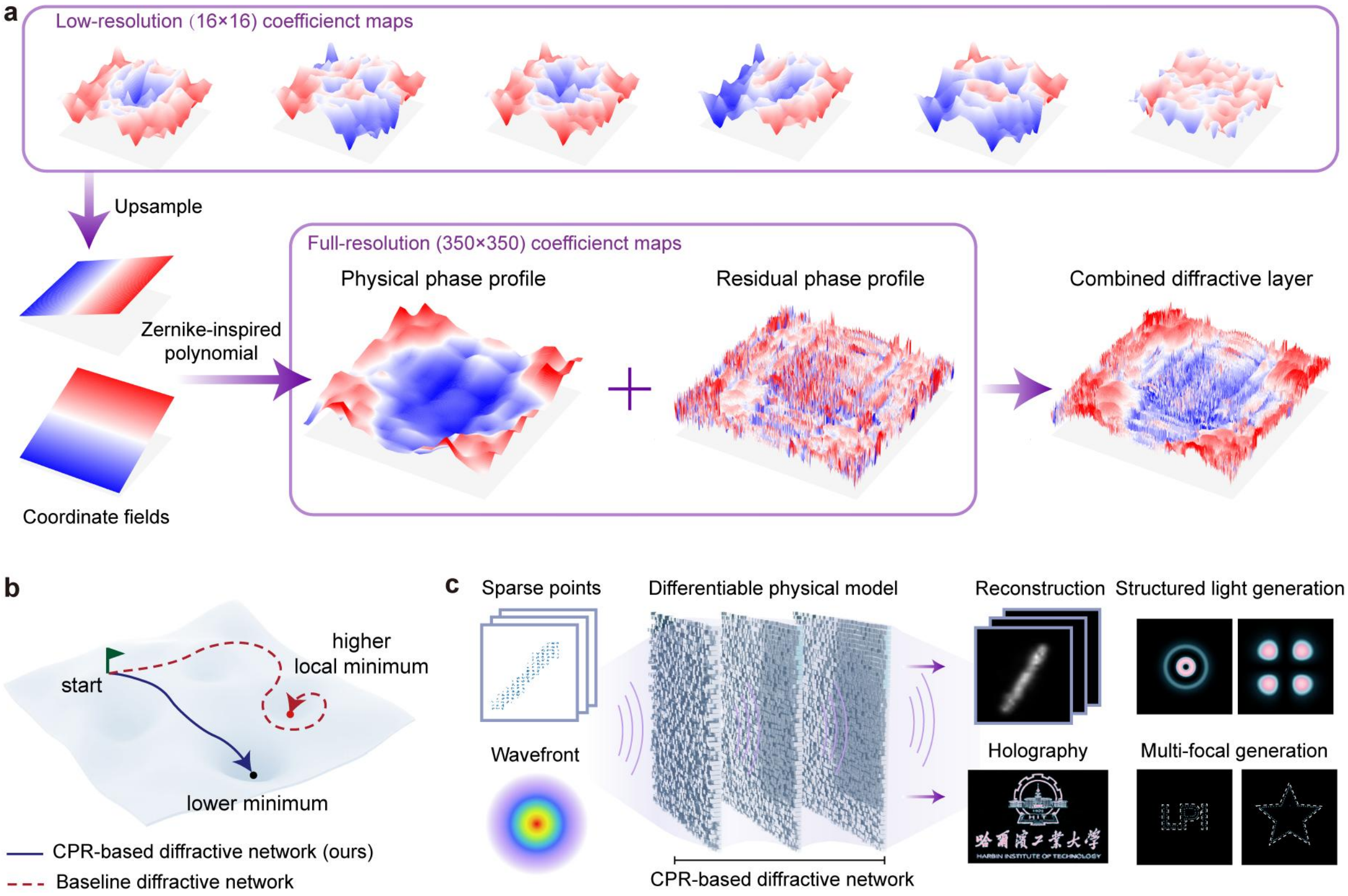

**Figure 1: Compressive phase-prior representation (CPR) for fast, parameter-efficient training of diffractive optical processors.** (**a**) Scheme depicting the CPR-based phase construction. Low-resolution coefficient maps were defined for spatially varying low-order phase components and combined with coordinate fields to generate a structured physical phase. The physical phase profiles were upsampled to the full modulation resolution and fused with residual phases to initialize each diffractive layer. (**b**) Conceptual optimization landscape illustrating the role of CPR. Compared with a randomly initialized baseline diffractive network, CPR provided a physically structured starting point that guided optimization toward lower-loss solutions with fewer training steps. (**c**) CPR-based optimization enabled diverse high-performance optical processors for sparse-point reconstruction, holography, structured-light generation, and multifocal wavefront formation.

## 2.2 Sparse-point reconstruction via diffractive optical computing

We first demonstrated the superiority of CPR approach through the training of diffractive networks for all-optical sparse-point reconstruction, a challenging learning-based task that requires a complete high-dimensional optical field to be inferred from severely undersampled measurements. Such optical inference is particularly attractive because diffractive processors can directly manipulate multidimensional optical information in parallel at the speed of light, potentially reducing the latency and energy overhead associated with conventional optical-to-electronic conversion and digital reconstruction. The optical processors aimed to reproduce a 490,000-dimensional optical field from sparse optical-field information sampled at only 512 points. For benchmarking purposes, we selected the standard MNIST[74] and Fashion-MNIST[75] datasets, each comprising 60,000 training images and 10,000 test images. All images were upsampled to $700 \times 700$ pixels and used as the targeted output (i.e. ground truth) of both sparse point reconstruction models. For each image, 512 two-dimensional sparse points were sampled from the foreground region and then smoothed using a Gaussian kernel (see **Methods** section for details). The resulting sparse optical field occupied only approximately 1.5% of the foreground region, thereby maintaining a highly sparse input representation. **Figure 2a** compares the sparse-point reconstruction results for images of handwritten digits and fashion objects by diffractive networks trained under various settings, i.e. the full CPR-based diffractive network, the CPR-only diffractive network using only the structured physical phase, and the baseline diffractive network with pixel-wise phase representations (see **Supplementary Figs. S1-S2** for more generation results). The optimized designs of phase-modulation layers of these three diffractive networks can be found in

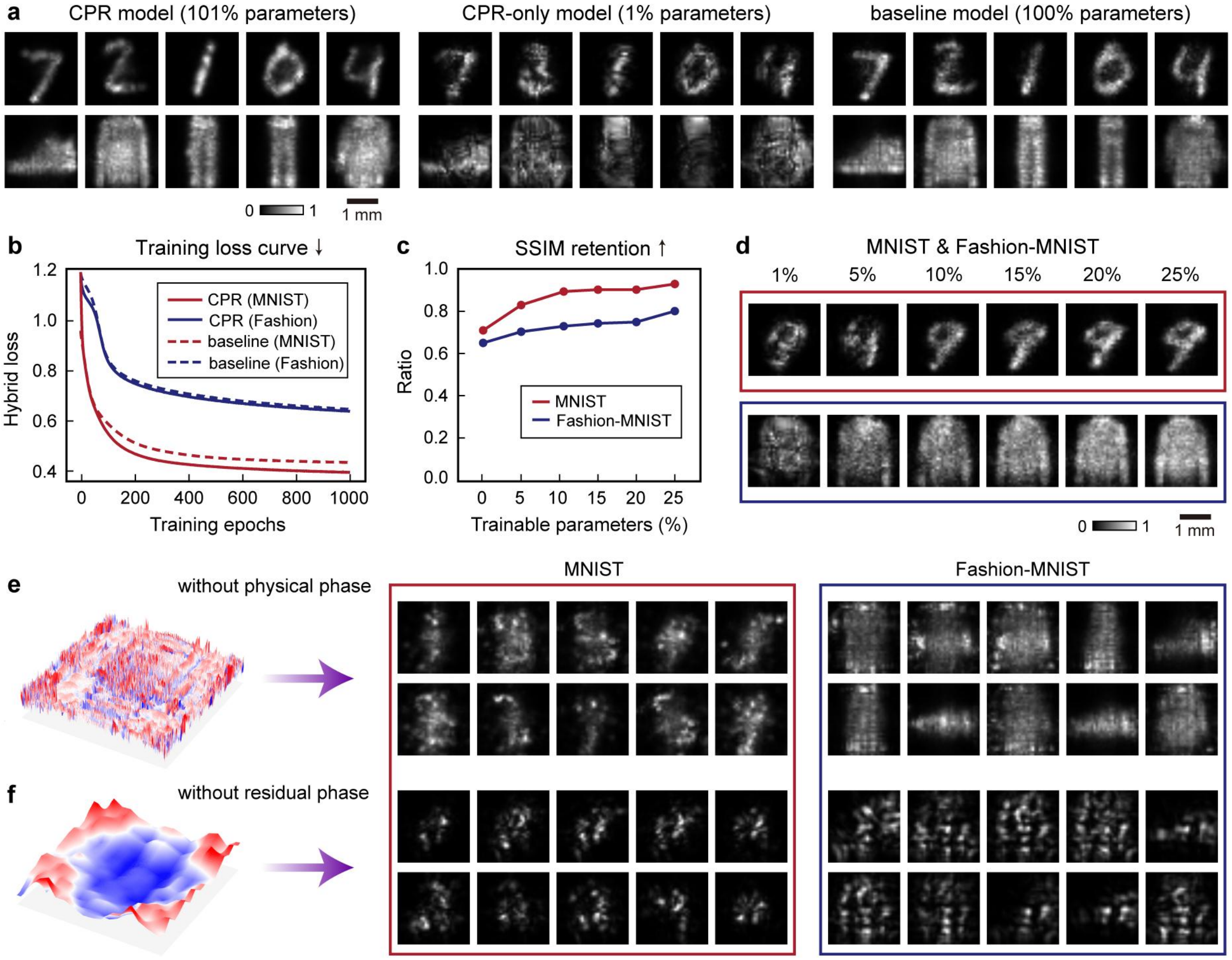

**Figure 2: Sparse-point reconstruction with CPR-based diffractive networks.** (**a**) Representative sparse-point reconstruction results obtained by the full CPR model, the CPR-only model (i.e. without the residual phase), and the baseline diffractive network (i.e. using pixel-by-pixel representation) tested on MNIST and Fashion-MNIST images. (**b**) Training loss curves under identical hyperparameters, evaluated using the hybrid loss function which included SSIM and MSE values. (**c**) SSIM retention of the CPR-only model under different trainable optical parameter ratios relative to the full-resolution baseline. (**d**) Representative sparse-point reconstructions from the CPR-only model as the trainable optical parameter ratio increases from 1% to 25%. (**e**) Ablation results obtained by removing the physical phase from the trained CPR model. (**f**) Ablation results obtained by removing the residual phase, leaving only the physical phase representation with ~1% of the baseline trainable parameters.

**Supplementary Figs. S3-5**. Compared with the baseline approach (i.e. the conventional pixel-by-pixel representation), the CPR-based diffractive network realized superb reconstruction quality featured by smoother strokes and fewer artifacts, indicating that the low-order physical priors provided an effective regularization for wavefront modulation. In addition, the CPR-only diffractive network without the residual terms achieved decent performance using far fewer (~1%) trainable optical parameters than the baseline network. In addition to realizing more optimized models, **Figure 2b** furthers shows the ability of our CPR approach to significantly shorten the training time. In this comparative study, all models were trained under the same hyperparameters and evaluated using the same loss function (see **Methods** section for details). On the MNIST task, CPR-based diffractive network reaches the final performance of the baseline diffractive network trained for 1,000 epochs after only 338 epochs, corresponding to an approximately threefold acceleration in convergence speed. On the more challenging Fashion-MNIST task, CPR-based diffractive network reaches the final baseline performance after 736 epochs, reducing the required number of training epochs by approximately 26% while achieving higher reconstruction quality.

We proceeded to demonstrate that the CPR method without residual phases could retain a considerable portion of model performance while achieving significant compression of the model size, which paved the way for scaling up the device dimension during design. **Figures 2c** and **2d** show the performance of the CPR-only diffractive network under different optical-parameter ratios relative to the full-resolution baseline, including both structural similarity index measure (SSIM) evaluation and representative reconstructed fields. The results showed that the use of structured physical priors realized competitive generative performance using only 1% to 25% trainable parameters. The compression ratio was readily tuned on demand by adjusting the coefficient matrices of the phase priors from $16 \times 16$ to $82 \times 82$, which could steadily improve the reconstruction quality on both MNIST and Fashion-MNIST images to 0.925 and 0.793 of the baseline performance, respectively (see **Supplementary Figs. S6-S7** for more generation results by CPR-only models). These results showed that the phase-modulation profiles of a diffractive processor could be highly compressed using structured physical priors, thereby allowing for fast device optimization based on a small design space.

To further justify the roles of the physical and residual phase components in CPR, we performed a comprehensive ablation study of the models. As shown in **Figure 2e**, we removed the learned physical phase from the trained CPR model and evaluated sparse-point reconstruction on both MNIST and Fashion-MNIST. In this ablated configuration, the diffractive neurons retained only the full-resolution residual phase. Although the network was still able to recover the coarse spatial extent of the target fields, the reconstructed intensity distributions were substantially blurred and exhibited pronounced background noise and degraded structural contrast. These results indicate that the residual phase alone retains limited capability for coarse reconstruction but is insufficient to establish the dominant wavefront transformation required for high-fidelity optical-field generation. Conversely, **Figure 2f** shows the reconstruction results after removing the residual phase and retaining only the compact physical phase representation. Despite eliminating approximately 99% of the trainable phase parameters, the resulting CPR-only model still generated high-contrast optical fields with substantially suppressed background noise. The reconstructed fields nevertheless showed some loss of global structural completeness and fine object details.

Using MNIST sparse-point reconstruction as a representative example, we analyzed the phase composition of CPR-guided diffractive networks across all three diffractive layers. **Figures 3a-i** shows the original and Zernike-reconstructed total, physical and residual phases, respectively. The reconstructed total phases closely resembled the corresponding physical phases, whereas the residual phases mainly contain weaker and finer spatial variations. This trend was further supported by the Zernike coefficient spectra. For example, in the first diffractive layer, the dominant coefficients of both the total phase (**Figure 3j**) and physical phase (**Figure 3k**) spaned approximately －0.5 to 1.5, whereas those of the residual phase (**Figure 3l**) were confined to approximately －0.1 to 0.1. Similar trends were observed in the second and third layers (**Figures 3m-r**), where the total- and physical-phase coefficients exhibit closely matched distributions and substantially larger amplitudes than the residual component (see **Supplementary Figs. S8-10** for more phase analysis in sparse-point reconstruction tasks). These results indicated that the physical phase captured the dominant task-relevant wavefront structure, while the residual phase provided weaker, predominantly higher-order corrections for fine-scale refinement.

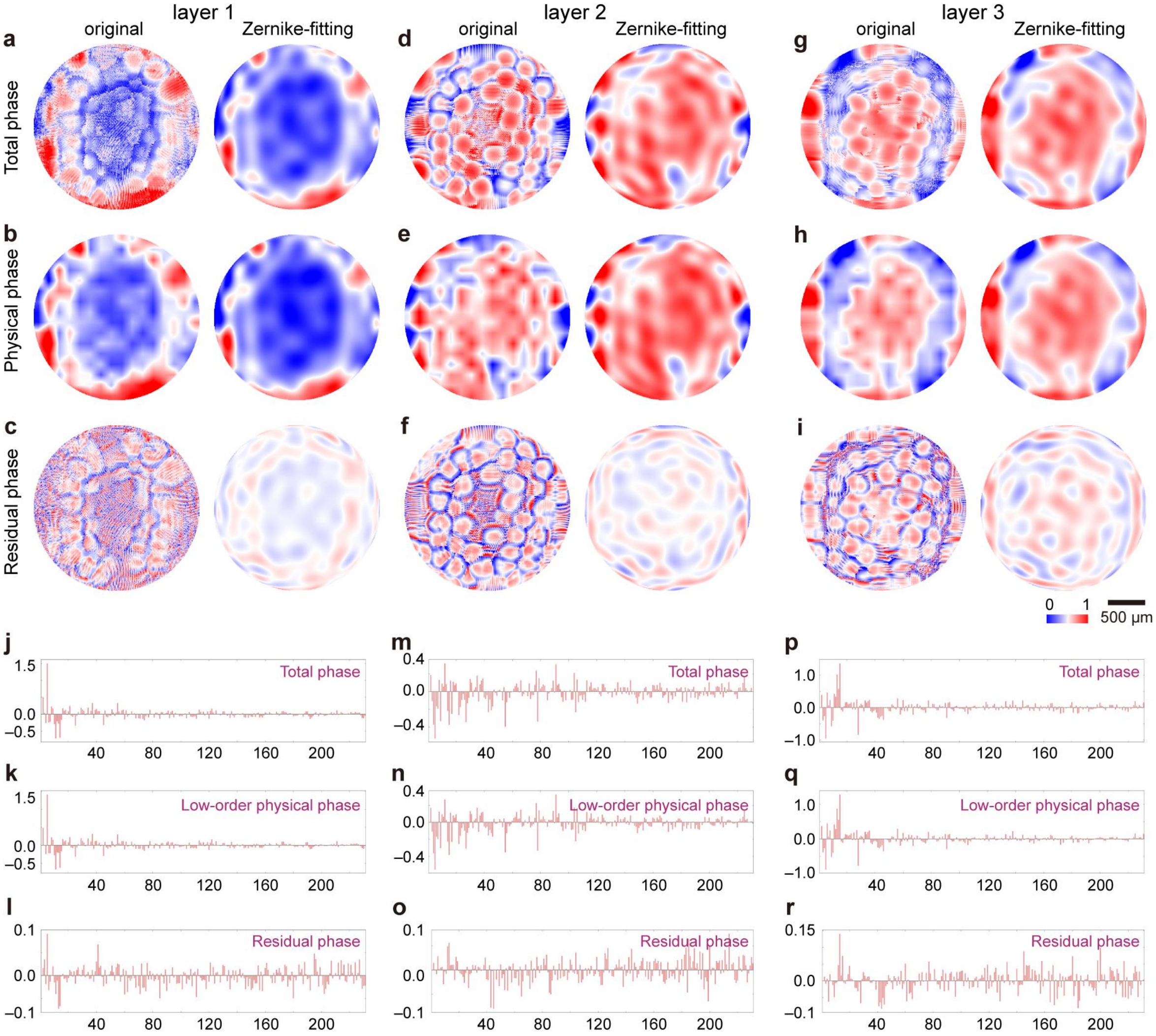

**Figure 3: Layer-wise Zernike modal analysis of the learned CPR phase distributions for MNIST sparse-point reconstruction.** (**a-c**) Original and Zernike-reconstructed total phase, physical phase and residual phase, respectively, for the first diffractive layer. (**d-f**) Corresponding phase distributions for the second diffractive layer. (**g-i**) Corresponding phase distributions for the third diffractive layer. The Zernike reconstructions were obtained using more than 220 modes. (**j-l**) Zernike coefficient distributions of the total, physical and residual phases, respectively, for layer 1. (**m-o**) Corresponding Zernike coefficients for layer 2. (**p-r**) Corresponding Zernike coefficients for layer 3. Across all three layers, the dominant Zernike components of the total phase are largely reproduced by the physical phase, whereas the residual phase exhibits substantially smaller modal amplitudes and mainly contributes higher-order corrections.

## 2.3 Compressive physical phase representation for versatile wavefront processing

Besides machine-learning tasks, our physics-driven parameter-efficient diffractive processors empowered broad range of applications that required precise wavefront shaping. Cascaded diffractive layers provided a compact platform for directly implementing these complex field transformations through parallel light propagation. **Figure 4** shows the performance of CPR-optimized diffractive networks on a series of tasks including holographic display, multifocal light focusing, and the generation of Laguerre-Gaussian (LG) and Hermite-Gaussian (HG) beams. In the holographic display task shown in Figure 4a and 4b, the goal was to reconstruct a continuous image-like optical field. CPR-based diffractive network achieved clearer visual reconstruction with sharper edge contours and finer structural details. In contrast, multifocal generation requires optical energy to be accurately allocated to multiple discrete focal positions. Designs of the diffractive optical elements are provided in **Supplementary Figs. S11-S12**, which demonstrate the phase distributions of the CPR models are smoother. Moreover, as shown in Figure 4c and 4d, CPR-based diffractive network more precisely reproduced the prescribed point distributions, including text-like and contour-shaped patterns, while improving focal uniformity and reducing structured background noise. In addition, the structured-light generation results in Figure 4e-h demonstrate that the CPR-based diffractive networks produced near-ideal optical modes, with sharp ring-shaped or lobe-shaped boundaries and optical energy highly concentrated around the target field structures. In comparison, the baseline model exhibits more pronounced background artefacts, parasitic intensity leakage and distorted lobe profiles. Detailed network architectures and training settings for these tasks are provided in **Methods** and **Supplementary Figs. S13-S14,** which demonstrate that the phase distributions of the CPR models significantly reduce the phase step between adjacent pixels.

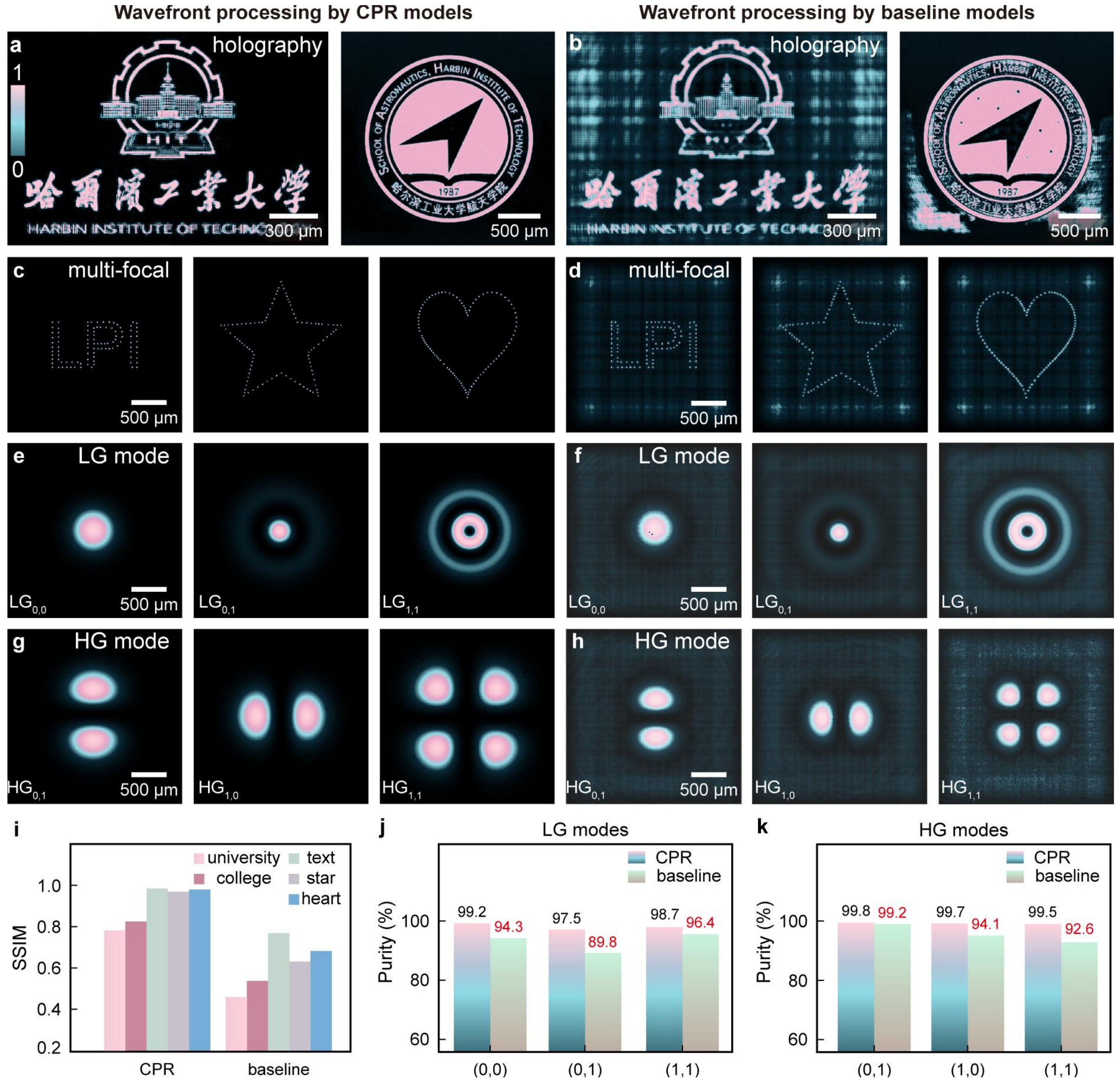

**Figure 4: Generalization of CPR to phase-only holography, multi-point light focusing and structured-light generation.** (**a**) Phase-only holographic reconstruction results generated by the CPR-based diffractive networks. (**b**) Multifocal light fields generated by the CPR-based diffractive networks, including text-like and contour-shaped focal patterns. (**c, d**) Laguerre-Gaussian and Hermite-Gaussian modes generated by the CPR-based diffractive network using a four-layer reflective-mode architecture under off-axis propagation. (**e**) Phase-only holographic reconstruction results generated by the baseline diffractive networks. (**f**) Multifocal light fields generated by the baseline, including text-like and contour-shaped focal patterns. (**g, h**) Laguerre-Gaussian and Hermite-Gaussian modes generated by the baseline diffractive networks. (**i**) SSIM comparison for holography and multifocal wavefront generation. (**j, k**) Quantitative mode-purity evaluation for Laguerre-Gaussian and Hermite-Gaussian mode generation using a four-layer transmissive diffractive network under coaxial propagation.

We further quantified the performance of CPR-based diffractive networks and the baseline model in wavefront manipulation tasks by metrics including SSIM and modal purity. As shown in Figure 4i, CPR-based diffractive network achieved higher SSIM values than the baseline for all tested holographic display targets (university and college emblems) and multifocal wavefront patterns (text, star, and heart shapes). The SSIM values obtained by CPR-based diffractive networks were 0.775, 0.813, 0.993, 0.984, and 0.991, respectively, whereas the baseline model reached only 0.436, 0.520, 0.784, 0.625, and 0.686. Because off-axis angular-spectrum propagation in the reflective-mode architecture introduces a tilted phase, direct evaluation of structured-light modal purity becomes more complicated. We therefore performed an additional quantitative modal analysis using a three-layer transmissive diffractive network under coaxial propagation. High-purity structured-light generation was particularly demanding because the output optical field must match the target mode in intensity, phase, and modal orthogonality. Even small phase errors would direct the optical intensity into non-target modes, causing modal crosstalk and reducing purity. Figures 4j and 4k show the modal purity scores of CPR-based diffractive networks and the baseline models for LG and HG mode generation, respectively. For the $LG_{0,0}$, $LG_{0,1}$ and $LG_{1,1}$ modes, CPR-based diffractive network achieves purities of 99.2%, 97.5% and 98.7%, respectively, compared with 94.3%, 89.8% and 96.4% for the baseline. For the $HG_{0,1}$, $HG_{1,0}$ and $HG_{1,1}$ modes, CPR-based diffractive network reaches purities of 99.8%, 99.7% and 99.5%, consistently exceeding the baseline values of 99.2%, 94.1% and 92.6%. In addition, we performed spatial- and frequency-domain analyses of the diffractive layers across these wavefront-shaping tasks. In all cases, the physical phase constitutes the dominant component of the learned wavefront, whereas the residual phase contributes only substantially weaker corrections. Further details are provided in **Supplementary Figs. S15-25**. These results showed that advantages of CPR extended beyond image-like reconstruction metrics to physically meaningful modal fidelity, enabling cleaner orthogonal mode generation with reduced modal crosstalk. By introducing a structured physical phase prior, CPR reduced the burden of purely pixel-wise optimization, suppressed task-irrelevant high-frequency fluctuations, and enabled efficient convergence toward physically consistent solutions.

## 2.4 Experimental demonstrations of CPR-based diffractive networks

We experimentally validated the performance of CPR-based diffractive network in both photonic computing and wavefront manipulation tasks. **Figure 5a-b** shows the optical layout and device configuration used to implement the CPR-based diffractive network architecture. To obtain uniform monochromatic illumination, a supercontinuum source was spatially filtered and spectrally selected by a bandpass filter centered at 635 nm, producing a coherent monochromatic beam as the input with an incidence angle of approximately 2.319°. The multilayer CPR-based diffractive network was implemented in a reflective-mode architecture consisting of a mirror and a spatial light modulator (SLM). The SLM was uniformly divided into four phase regions, each containing $700 \times 700$ modulation units over an area of 2.52 mm × 2.52 mm. The lateral center-to-center spacing between adjacent regions was 3.24 μm, and the axial propagation distance between layers was 8 cm (see **Supplementary Fig. S26** for details of the actual experimental optical path). The first layer could be selectively used to load the encoded input information, whereas the remaining three layers were used to implement the diffractive processor. The final optical-field distribution at the imaging plane was captured by a complementary metal-oxide-semiconductor detector. Further experimental details are provided in **Methods**. **Figure 5c-d** show the sparse-point reconstruction results obtained by CPR-based diffractive network on MNIST and Fashion-MNIST, respectively. The first phase layer in the reflective mode was used to load the inverse-diffraction-encoded sparse-point wavefront, which consisted of 512 pixel points. After linear transformation through the three-layer diffractive processor, the reconstructed optical fields were formed at an axial distance of 32 cm and showed strong agreement with the simulated results. **Figure 5e-h** show the experimental results of CPR-based diffractive network in versatile wavefront processing, including holographic display, multifocal wavefront generation, and structured-light emission in LG and HG modes. CPR-based diffractive network achieved strong experimental performance across all these tasks, with only minor deviations from the simulations. These deviations mainly arise from idealized assumptions in the physical model, including noise associated with the coherence of the light source, the finite 8-bit modulation depth of the SLM, aberrations introduced by the lens group and deviations in the propagation angle. These effects may be further mitigated by incorporating the hardware response into the training process through in-situ learning[24]. Overall, these results experimentally verify the capability of CPR as a structured physical-prior initialization strategy, showing that it can reduce the search burden of diffractive neural networks and provide a route toward high-performance optical processors for computing and programmable wavefront control.

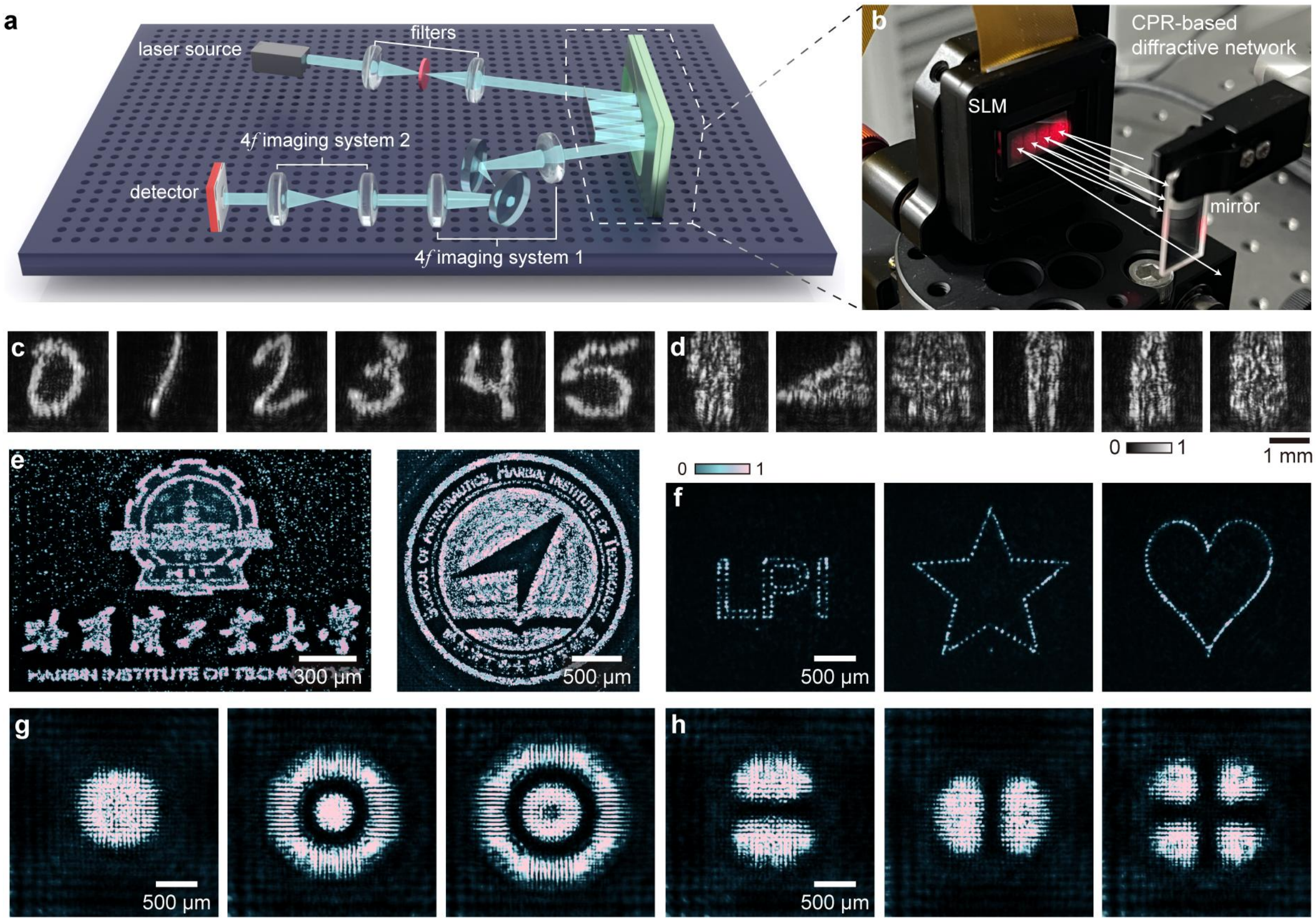

**Figure 5: Experimental validation of the CPR-based diffractive networks.** (**a**) Schematic of the optical setup used to implement the CPR-diffractive network architecture. (**b**) Photograph of the reflective-mode configuration, in which the multi-layer diffractive processor is implemented using a spatial light modulator and a mirror. (**c, d**) Experimental sparse-point reconstruction results on the MNIST and Fashion-MNIST datasets, respectively. (**e**) Experimental holographic reconstruction results, showing high-fidelity image-like optical fields generated by CPR-diffractive network. (**f**) Experimental multifocal wavefront generation results, including text-like and contour-shaped focal patterns. (**g, h**) Experimental structured-light generation results for Laguerre-Gaussian and Hermite-Gaussian modes, respectively. The optical path in (a) includes a 635 nm laser, a spatial filtering system, two 4f imaging systems, a reflective-mode diffractive processor and a detector. These results demonstrate the experimental implementation of CPR-diffractive network for photonic computing and programmable wavefront manipulation.

# Discussion

This work presents a compressive, parameter-efficient representation of diffractive networks based on physics driven priors to enable fast, effective optimization. The method decomposed the phase profile of each diffractive layer into a spatially varying, low-resolution physical phase profile and a supplementary full-resolution residual phase, with the residual component selectively removed in the CPR-only configuration for stronger parameter compression. This representation improved training efficiency in the full CPR model, while the CPR-only model retained strong task performance using only approximately 1% of the baseline trainable optical parameters. This strategy further establishes a general training paradigm for diffractive networks that was compatible with both photonic computing and programmable wavefront manipulation.

CPR addressed an important bottleneck in large-scale diffractive networks, namely the limited training efficiency and performance stability caused by high-dimensional pixel-wise representation of the phase layers. By introducing structured physical priors at the initialization stage, CPR guided optical layers to approach the target transformation more efficiently in the optimization space without permanently constraining the final phase to a global low-order subspace. Even when the number of training epochs is reduced to approximately 30% of the baseline, CPR-based diffractive network reaches the baseline performance. In configurations using only the physical phase, CPR also substantially compressed redundant optical parameters while retaining effective wavefront representation capability. Our experimental prototype operated successfully in complex photonic computing and wavefront manipulation tasks, enabling parameter-efficient, robust and accurate optical transformations. Looking forward, our approach provided an efficient strategy to the optimization of diverse photonic neural networks[76-78] and paved the way toward high-performance optical processors for wearable augmented reality systems, LiDAR point-cloud sensors and programmable beam shapers.

# METHODS

## Forward-propagation model of diffractive neural networks

CPR-based diffractive networks consisted of $L$ reflective diffractive layers and the input of networks was achieved through amplitude coding or set to unit-amplitude plane wave. Forward propagation of such electromagnetic field through the diffractive network was modeled as a combination of (1) free-space optical propagation between the $l^{th}$ and $(l + 1)^{th}$ network components (where $l = 0, 1, 2, . . . , L$), and (2) the modulation of the optical field by the reflective diffractive layers ($l = 1, . . . , L+1$), which functioned as the modulators of the complex transmittance. The abovementioned propagation of the optical field in air was modeled by the off-axis angular spectrum method.[79] By the law of reflection, the tilted propagation, mirror reflection, and another tilted propagation of 2D complex optical field profile $u_l(\mathbf{r})$ between the $l^{th}$ and $(l+1)^{th}$ diffractive layer were equivalent to a single tilted-plane propagation an axial distance of $d$, which was modeled by the off-axis angular spectrum method:

$$P_{\boldsymbol{z_l}} u_l(\boldsymbol{r}) = \mathcal{F}^{-1}\{\mathcal{F}\{u_l(\mathbf{r})\}H(f_x, f_y; d; a, b)\} \tag{1}$$

where the operator $P_{\boldsymbol{z_l}}$ represented the free-space propagation, operator $\mathcal{F}$ ($\mathcal{F}^{-1}$) was the two-dimensional (inverse) Fourier transform, $a$ and $b$ denoted the translational displacements of the $l^{th}$ layer relative to the previous layer along the $x$ and $y$ directions, respectively, and $H(f_x, f_y; d; a, b)$ was the transfer function of the off-axis angular spectrum method:

$$H(f_x, f_y; d; a, b) = \begin{cases} 0, & {f_x}^2 + {f_y}^2 > \frac{1}{\lambda^2} \\ \exp\left[j2\pi(z_l\sqrt{\frac{1}{\lambda^2} - f_x^2 - f_y^2} + f_x a + f_y b)\right], & {f_x}^2 + {f_y}^2 \leq \frac{1}{\lambda^2} \end{cases} \tag{2}$$

where $j = \sqrt{-1}$, $\lambda$ was the illumination wavelength, and $f_x$, $f_y$ were the spatial frequencies on the $x$-$y$ plane, orthogonal to the direction of the wave propagation.

In simulations, CPR-based diffractive networks used a 3.6-μm minimum lateral sampling pitch. Illumination was monochromatic at 635 nm. For field propagation, an off-axis plane wave with a $2.319°$ tilt phase sequentially illuminated three jointly optimized free-space diffractive processors. The axial spacing between adjacent planes was 8 cm, and the distance from the last plane to the sensor was also 8 cm. Each diffractive plane contained 350 × 350 trainable features, which were up-sampled 2× in x and y to 700 × 700 to drive the SLM.

## Training procedures of CPR-based diffractive networks

For sparse-point reconstruction on the full MNIST and Fashion-MNIST datasets, each image was first upsampled to a resolution of 700 × 700 using bilinear interpolation and then converted into a sparse point-cloud representation. A fixed number of points, set to 512 in this work, was sampled from the effective foreground region according to the image intensity, so that the sampled coordinates were concentrated around the digit or object structure. Each discrete point was then treated as a local optical source and expanded using a two-dimensional Gaussian kernel. The input optical amplitude was therefore formed by the superposition of Gaussian spots, with their positions determined by the sampled point coordinates and their weights determined by the local image intensity. After normalization, this sparse amplitude field was loaded onto the input plane, while the complete original image was used as the reconstruction target. Both tasks used the same three-layer diffractive processor, where the 350 × 350 modulation units in each layer were upsampled by a factor of 2 using nearest-neighbour interpolation, and the axial spacing between adjacent layers was 8 cm. For the training of sparse-point reconstruction, we adopted the Adam optimizer with a learning rate of $10^{-4}$ and a hybrid loss function that combined MSE, SSIM, and a regularization term for the diffraction efficiency (DE) of the optical module in the system. To balance optical constraints with visual fidelity, we optimized a hybrid physics-informed loss that coupled pixel-level perceptual terms with a DE regularization:

$$\mathcal{L}(\theta) = \min_{\theta} \{1 + \alpha \mathrm{MSE}(\mathcal{O}_{tgt}, s\mathcal{O}_{CPR}) - \beta \mathrm{SSIM}(\mathcal{O}_{tgt}, s\mathcal{O}_{CPR}) + \gamma \mathrm{DE}(i, \mathcal{O}_{CPR})\} \tag{3}$$

where $\mathcal{O}_{tgt}$, $\mathcal{O}_{CLPI}$ and $i$ were the target images, generated images, and input irradiance, respectively; $s$ was a scaling factor, and $\alpha$, $\beta$, $\gamma$ were empirical weights.

For holographic display and multifocal light field generation, the CPR-based diffractive network was trained to transform an unencoded ideal plane wave into a prescribed intensity distribution at the output plane. For holographic display, the target patterns were zero-padded around the boundaries to a size of $700 \times 700$ pixels and normalized as continuous image-like intensity maps. For multifocal generation, the target patterns were constructed by assigning discrete focal positions according to the desired text or contour shape, with a total of 100 focal points. Each focal point was broadened using a two-dimensional Gaussian kernel to generate a continuous intensity distribution with finite focal size. The physical parameters of the diffraction layer and the sparse-point reconstruction were completely identical in both tasks, and they were optimized using the AdamW optimizer with a learning rate of 0.01, a batch size of 1 and 10,000 training epochs. The loss function was also the same as Eq. 3.

For structured-light generation, the CPR-based diffractive network was required to convert an incident plane wave into analytically defined LG or HG modes. Unlike holographic display and multifocal generation, which mainly evaluate intensity reconstruction, structured-light generation requires the output field to match the target mode in both amplitude and phase. Therefore, in addition to the loss function in Eq. 3, we introduced a modal-purity loss based on the normalized complex-field overlap between the generated field and the target mode. The modal purity was defined as:

$$P(\mathcal{O}_{tgt}, s\mathcal{O}_{CPR}) = \frac{\left|\langle s\mathcal{O}_{CPR}, \mathcal{O}_{tgt}\rangle\right|^2}{\langle s\mathcal{O}_{CPR}, s\mathcal{O}_{CPR}\rangle\langle \mathcal{O}_{tgt}, \mathcal{O}_{tgt}\rangle} \tag{4}$$

where $\langle \cdot, \cdot \rangle$ denotes the complex inner product over the output plane. The modal-purity loss was then defined as:

$$\mathcal{L}_2(\theta) = \min_{\theta} \{\mathcal{L}(\theta) + \lambda[1 - P(\mathcal{O}_{tgt}, s\mathcal{O}_{CPR})]\} \tag{5}$$

This metric quantifies the fraction of optical energy projected onto the desired LG or HG mode. A value close to one indicates that the generated field is highly consistent with the target mode and has minimal crosstalk with other orthogonal modes. During training, minimizing $1 - P(\mathcal{O}_{tgt}, s\mathcal{O}_{CPR})$ encourages the output field to preserve the correct phase structure, modal symmetry and orthogonality. The hyperparameters, including the number of diffractive layers, propagation distance and learning rate, were kept the same as those used for the holographic display task.

## Experimental set-up

The light source employed in this experiment was a supercontinuum laser (model SC-PRO-M-PP) manufactured by Wuhan Yangtze Soton Laser Co., Ltd. Band-pass filtering of the source used 25.4-mm diameter filters from Shenzhen Lubon Optical Technology Co., Ltd. (LBTEK), centered at 635 ± 2 nm with FWHM 10 ± 2 nm (MBF10 series). Spatial filtering employed an LBTEK PS1-20H precision pinhole with 20 ± 2 μm aperture. Flat mirrors were silver-coated on Borofloat 33 substrates (LBTEK PMR10-AG, $25.0 \times 36.0$ $mm^2$, 1 mm thick). For the reflection mode, we used the same mirror specification in a $9.5 \times 20.0$ $mm^2$ format. The experiment employed a phase-only-modulation SLM (model HDSLM360) manufactured by UPOLabs of Shanghai Realic Information Technology Co., Ltd. The SLM consisted of $3840 \times 2160$ active units with a pixel size of 3.6 μm. For all models, each diffractive unit/neuron was represented by a supercell of 2 $\times$ 2 SLM pixels, forming an equivalent neuron size of 7.2 $\times$ 7.2 $\mu m^2$. In the benchmark datasets generation, the panel of the SLM was divided into 4 consecutive square-shaped modulation regions (each with 350 $\times$ 350 diffractive neurons), which were programmed to load the phase distributions to represent the input and the three diffractive layers $\phi_{\ell,\mathrm{CPR}}(x, y)$ ($l$ = 1, 2, 3), respectively. A margin of 0.72 mm, where the SLM pixels were inactive, was placed between the 4 active regions (phase loading only in the fourth region of the SLM during the structured light generation experiments to reduce the influence of zero-order light) to avoid crosstalk. The reflective mirror was placed in parallel with the SLM surface at a distance of 4 cm to form the reflection-mode diffractive network. For image generation, a uniform light spot with a 10 mm diameter was illuminated on the first active SLM region with an incidental angle of ~2.319° to read the input phase, which was then processed optically by a combination of free-space propagation, mirror reflection, and phase tuning. Imaging was captured with an LBTEK STC-MCS1242POE multi-colored area-scan camera featuring 1280 $\times$ 1024 active pixels with a 5.3 $\times$ 5.3 $\mu m^2$ pixel pitch.

# DECLARATIONS

## Availability of data and materials*:*

The data that support the findings of this study are available from the corresponding author upon reasonable request. The Supporting Information is available free of charge via Springer.

## Competing interests

The authors declare no competing financial interest.

## Funding

This research was supported by National Natural Science Foundation of China (grant no. 62535008, 62405076); the Guangdong Major Project of Basic Research (2025B0303000008); the Guangdong Basic and Applied Basic Research Foundation (2025A1515011713); the Shenzhen Science and Technology Program (no. JCYJ20240813104929039, JCYJ20250604145557075). J.H. was also supported by the research funding of Key Laboratory of Photonic Technology for Integrated Sensing and Communication, Ministry of Education, Guangdong University of Technology, Guangzhou.

## Authors’ contributions

J.H. conceived the initial idea. N.C. performed the design and training of the model assisted by Y.S., S.W., G.Q., Q.Y., K.C.. S.W., N.C., and J.H. worked on the analysis of the resulting models. Y.S., and N.C. conducted the imaging test. All the authors contributed to the preparation of the manuscript. K.C., and J.H. supervised the research.